\documentclass[conference,letterpaper]{IEEEtran}
\IEEEoverridecommandlockouts
\usepackage{amsmath,amssymb,amsfonts}
\usepackage{bm}
\usepackage{booktabs}
\usepackage{cite}
\usepackage{graphicx}
\usepackage{array}
\usepackage{url}
\usepackage{algorithm}
\usepackage{subcaption}
\usepackage{algpseudocode}
\usepackage{tikz}
\usepackage{fancyhdr}
\usetikzlibrary{calc,arrows.meta,positioning, fit, backgrounds}
\usepackage{tikz-3dplot}
\usepackage[
    bookmarks=false,
    colorlinks=true,
    citecolor=blue,
    linkcolor=blue,
    urlcolor=blue
]{hyperref}
\definecolor{themeTeal}{RGB}{0,128,128}
\definecolor{themeBlue}{RGB}{41,121,255}
\definecolor{themeOrange}{RGB}{245,124,0}
\definecolor{themeGray}{RGB}{100,110,120}

\newcommand{\GDOP}{\mathrm{GDOP}}
\newcommand{\tr}{\operatorname{tr}}
\newcommand{\adj}{\operatorname{adj}}
\newcommand{\Trefresh}{T_{\mathrm{refresh}}}

\title{Fast GDOP-Aware GNSS/LEO Measurement Selection via Cached Tetrahedral-Volume Geometry}

\author{
\IEEEauthorblockN{
Abdelgabar Ahmed\textsuperscript{1},
Nour Kouzayha\textsuperscript{1},
Tarig Ballal\textsuperscript{2},
and Tareq Y. Al-Naffouri\textsuperscript{1}
}

\IEEEauthorblockA{
\textsuperscript{1}Electrical and Computer Engineering Program,
Computer, Electrical and Mathematical Sciences and Engineering (CEMSE),\\
King Abdullah University of Science and Technology (KAUST), Thuwal 23955-6900, Saudi Arabia.
}

\IEEEauthorblockA{
\textsuperscript{2}Aerospace Engineering Department,
IRC Aviation \& Space Exploration\\
King Fahd University of Petroleum \& Minerals (KFUPM),
Dhahran 34464, Saudi Arabia
}
\IEEEauthorblockA{
abdelgabar.ahmed@kaust.edu.sa,
nour.kouzayha@kaust.edu.sa,
tarig.ahmed@kfupm.edu.sa,
tareq.alnaffouri@kaust.edu.sa
}
}

\fancypagestyle{firstpagecopyright}{%
  \fancyhf{}

  \fancyfoot[C]{%
    \begin{minipage}[t]{\textwidth}
      \normalfont\footnotesize\raggedright
      \textcopyright{} 2026 IEEE.
      Personal use of this material is permitted.
      Permission from IEEE must be obtained for all other uses,
      in any current or future media, including
      reprinting/republishing this material for advertising or
      promotional purposes, creating new collective works,
      for resale or redistribution to servers or lists,
      or reuse of any copyrighted component of this work
      in other works.
    \end{minipage}%
  }
}

\begin{document}

\IEEEaftertitletext{%
  \par\noindent
  \begin{minipage}{\textwidth}
    \footnotesize\raggedright
    \textit{This is the author-accepted manuscript.
    Accepted for presentation at the 2026 IEEE Navigation
    Conference (NAVICON), Munich, Germany.}
  \end{minipage}%
  \par\vspace{0.6em}%
}

\maketitle
\thispagestyle{firstpagecopyright}

\begin{abstract}
Redundant Global Navigation Satellite System (GNSS) and emerging Low Earth Orbit Positioning, Navigation, and Timing (LEO PNT) architectures can provide substantially more range measurements than required for a single snapshot navigation update, motivating fast geometry-aware subset selection. This paper develops a tetrahedral-volume formulation for the common-clock four-state pseudorange model, linking the Geometric Dilution of Precision (GDOP) to the accumulated-volume of four-satellite line-of-sight (LOS) configurations. This structure yields a deterministic volumetric score and a weighted 4-uniform hypergraph interpretation of the selection problem. Building on this formulation, we propose a Volume-Greedy (VG) selector that ranks candidates using marginal tetrahedral-volume gains, avoiding matrix inversion during candidate scoring. To reduce repeated geometric precomputation, we further introduce a cached-geometry VG mode that amortizes volumetric-weight construction across navigation epochs while preserving per-epoch subset updates. Experiments using representative GPS/Galileo/BeiDou geometries and a hypothetical range-capable LEO layer show that the proposed selector closely tracks GDOP-based references while providing substantial amortized speedups.
\end{abstract}


\section{Introduction}

Redundant range measurements are increasingly available from multi-constellation Global Navigation Satellite System (GNSS) and emerging  Low Earth Orbit Positioning, Navigation, and Timing (LEO PNT) architectures. Modern receivers can observe far more satellites than the minimum four required for a snapshot pseudorange position-and-clock solution, while hosted-payload or cooperative LEO concepts may provide additional range-like sources with increased angular diversity~\cite{reid2018broadband,iannucci2024fused}. This redundancy can improve availability and positioning geometry, but it also enlarges the candidate set that must be scheduled, screened, and processed. Fast geometry-aware satellite selection is therefore needed to preserve strong positioning geometry with low online computation, particularly for low-power receivers and battery-constrained Internet of Things (IoT) devices~\cite{grenier2023survey}.

The standard snapshot geometry metric is Geometric Dilution of Precision (GDOP), which relates measurement errors to position-and-clock error amplification. Classical GDOP formulations connect geometry to volumes, areas, and lengths induced by receiver-to-satellite line of sight (LOS) unit vectors~\cite{massatt1990geometric}. In particular, four-satellite GDOP is closely linked to the volume of the tetrahedron formed by LOS endpoints~\cite{hsu1994relations}. For larger visible sets, convex-geometry and polyhedron-volume methods have been proposed to reduce the candidate set~\cite{blancodelgado2010satellite,kong2014bdsgps}, but volume maximization is not generally a GDOP surrogate beyond the four-measurement case~\cite{blancodelgado2017relation}. 
Other approaches include GDOP greedy selection using Sherman--Morrison matrix updates~\cite{shi2023fast}, continuous real-time selection~\cite{yu2022fast}, power-series approximation~\cite{liu2024superfast}, convex and mixed-integer optimization~\cite{zewge2025fast}, learning- or clustering-based selection~\cite{huang2018deeplearning,jing2025fast}, and linear-complexity projection-based greedy selection~\cite{ko2024gdop}. These methods reduce selection cost through recursive updates, approximate scores, optimization relaxations, or learned decision rules. In this work, we take a complementary direction by exploiting the reusable volumetric structure of the common-clock pseudorange geometry, enabling the dominant four-satellite geometry terms to be cached and amortized across high-rate navigation epochs.

LEO-augmented navigation introduces additional selection challenges. Recent studies increasingly consider multi-objective settings involving Doppler geometry, signal strength, residual visibility time, and communication-navigation trade-offs~\cite{dai2025fast,tao2025satellite,li2024joint}. These works are highly relevant for opportunistic or communication-assisted LEO navigation, but Doppler- or frequency-based observables lead to geometry matrices that differ from the standard four-column pseudorange design matrix. To preserve the classical pseudorange GDOP framework under dense LEO layers, alternative selection architectures, such as the projection-based method in~\cite{ko2024gdop}, similarly restrict their optimization to standard range-based geometries, establishing them as directly comparable benchmarks for range-capable LEO PNT.
In this paper, we focus on the common-clock pseudorange model, corresponding to GNSS and cooperative or sufficiently corrected range-capable LEO measurements. Uncorrected opportunistic LEO signals with transmitter timing, ephemeris, beam-bias, or frequency-drift uncertainty require expanded state models beyond the tetrahedral LOS framework considered here~\cite{qin2026timing}. For augmented pseudorange models with additional clock or bias states, the volumetric formulation scales accordingly, substituting the 3D tetrahedron volumes with squared higher-dimensional minors.

Motivated by these requirements, this paper develops a deterministic, geometry-driven selection framework for the common-clock pseudorange model. The proposed Volume-Greedy (VG) approach uses tetrahedral-volume information to guide subset selection and enables this information to be reused across navigation epochs. Our results highlight the potential of geometric reuse to reduce online selection effort while maintaining competitive GDOP performance.

The primary contributions of this paper are:
\begin{enumerate}
\item We formulate accumulated squared tetrahedral volume as a weighted 4-uniform hypergraph score and develop a deterministic VG selector based on its marginal gains.
\item We develop a cached VG implementation that amortizes geometric precomputation across navigation epochs by reusing volumetric weights within each refresh interval and rerunning selection over currently usable cached candidates.
\item We evaluate selection runtime and GDOP under GNSS and hypothetical range-capable LEO geometries, quantifying the tradeoff between computational cost and selection quality across cache-refresh intervals.
\end{enumerate}

\section{Satellite Geometry and Volumetric Score}
\label{sec:snapshot_geometry}

Let \(\mathcal{A}\) denote the usable satellite set available in a single snapshot after elevation-mask screening and measurement-quality filtering, and let \(N=|\mathcal{A}|\) be the active candidate-pool size. In modern multi-constellation GNSS or dense LEO PNT settings, \(N\) can substantially exceed the number of measurements that a low-complexity receiver can process at every navigation update. The receiver must therefore down-select a compact subset
\begin{equation}
    S \subseteq \mathcal{A}, 
    \qquad 
    |S| = n, 
    \qquad 
    n \ll N,
\end{equation}
to drive the navigation solution. The ideal geometry-driven selection problem is
\begin{equation}
    S^\star 
    = 
    \arg\min_{\substack{S \subseteq \mathcal{A} \\ |S| = n}} 
    \mathrm{GDOP}(S).
    \label{eq:exact_subset_selection_problem}
\end{equation}
The objective in \eqref{eq:exact_subset_selection_problem} depends only on the relative line-of-sight geometry of the selected measurements. Let \(\mathbf u_i\in\mathbb R^3\) denote the LOS unit vector from the receiver to satellite \(i\in\mathcal A\). Under a corrected common-clock pseudorange model, each GNSS or pseudorange-like LEO measurement contributes the four-state observation row
\begin{equation}
    \mathbf h_i
    =
    \begin{bmatrix}
        \mathbf u_i^T & 1
    \end{bmatrix}.
\end{equation}
Stacking the rows associated with \(S=\{i_1,\ldots,i_n\}\) yields the subset geometry matrix and normal matrix
\begin{equation}
    \mathbf H_S
    =
    \begin{bmatrix}
        \mathbf u_{i_1}^T & 1\\
        \vdots & \vdots\\
        \mathbf u_{i_n}^T & 1
    \end{bmatrix},
    \qquad
    \mathbf A_S
    =
    \mathbf H_S^T\mathbf H_S .
    \label{eq:geometry_normal_matrix}
\end{equation}
For a nonsingular \(\mathbf A_S\), the squared GDOP can be written as
\begin{equation}
    \GDOP^2(S)
    =
    \tr\!\left(\mathbf A_S^{-1}\right)
    =
    \frac{\tr\!\left(\adj(\mathbf A_S)\right)}
    {\det(\mathbf A_S)}.
    \label{eq:gdop_adj_det}
\end{equation}
Solving \eqref{eq:exact_subset_selection_problem} by exhaustive search requires evaluating \(\binom{N}{n}\) subsets, each involving the GDOP matrix expression in \eqref{eq:gdop_adj_det}. Even greedy GDOP-based selection requires repeated matrix-based candidate scoring~\cite{shi2023fast}. This motivates a lower-complexity geometric score that can rank candidate satellites efficiently during greedy expansion.

To expose the geometric structure that can be reused for fast selection, we separate the squared GDOP expression into its adjoint-trace numerator and determinant denominator:
\begin{equation}
\begin{aligned}
    \GDOP^2(S)
    &=
    \frac{K(S)}{\mathcal D(S)},\\
    K(S)
    =
    \tr\!\left(\adj(\mathbf A_S)\right)&,
    \quad
    \mathcal D(S)
    =
    \det(\mathbf A_S).
\end{aligned}
\label{eq:gdop_ratio_kd}
\end{equation}
Although exact minimization of GDOP depends both on $K(S)$ and $\mathcal{D}(S)$, the denominator $\mathcal{D}(S)$ captures the dominant spatial structure of the positioning dilution profile~\cite{blancodelgado2017relation}. Maximizing this term, therefore, provides a low-complexity proxy for candidate ranking. In this work, we focus explicitly on $\mathcal{D}(S)$ because it admits accumulated-volume decomposition and enables matrix-free marginal updates. Furthermore, as demonstrated in Sec.~\ref{sec:results}, the denominator-based selection closely tracks the exact GDOP-based references in the evaluated GNSS and LEO geometries.

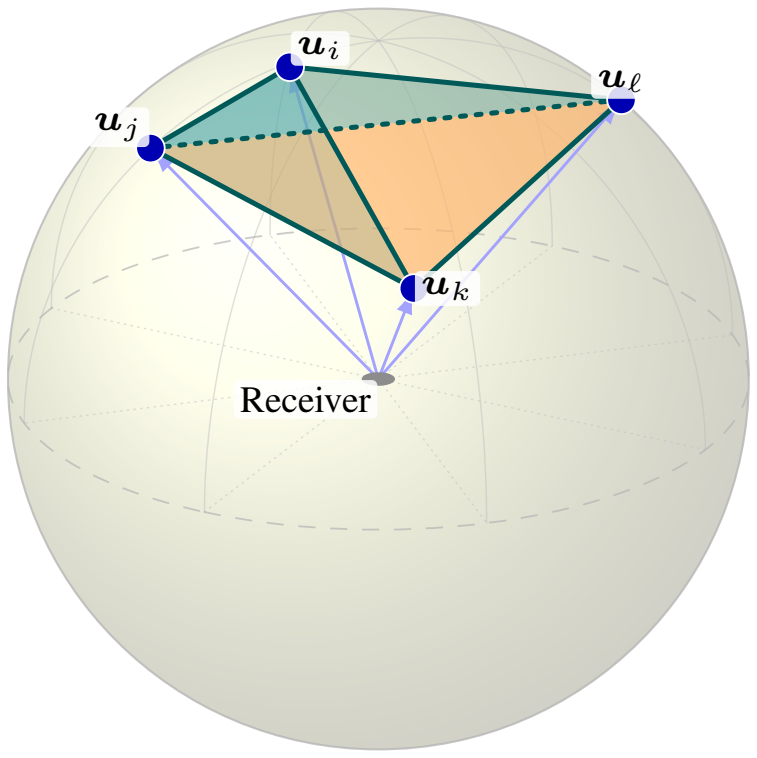
\begin{figure}[t]
\centering
\tdplotsetmaincoords{66}{118}
\begin{tikzpicture}[
    tdplot_main_coords,
    scale=2.45,
    line cap=round,
    line join=round,
    >=Latex,
    los/.style={draw=blue!36, line width=0.55pt, -{Latex[length=1.7mm,width=1.1mm]}},
    tetedge/.style={draw=teal!70!black, line width=0.95pt},
    tetedgeDot/.style={draw=teal!70!black, line width=0.95pt, dotted},
    satpt/.style={circle, draw=white, line width=0.35pt, fill=blue!70!black, inner sep=1.9pt},
    lab/.style={font=\scriptsize, fill=white, fill opacity=0.85, text opacity=1, inner sep=1.2pt, rounded corners=1pt},
    gridline/.style={black!25, line width=0.28pt, opacity=0.48},
    outline/.style={gray!60, line width=0.4pt, opacity=0.75}
]

\coordinate (O)  at (0,0,0);
\coordinate (ui) at (-0.579,-0.579,0.574);
\coordinate (uj) at ( 0.455,-0.455,0.766);
\coordinate (uk) at ( 0.646, 0.452,0.616);
\coordinate (ul) at (-0.542, 0.455,0.707);

\shade[tdplot_screen_coords, ball color=yellow!32, opacity=0.30] (0,0) circle (1);
\draw[tdplot_screen_coords, outline] (0,0) circle (1);


\foreach \az in {0,45,...,315} {
    \draw[gridline, densely dotted]
        (0,0,0) -- ({cos(\az)}, {sin(\az)}, 0);

    \draw[gridline]
        plot[domain=0:90, samples=60, variable=\el]
        ({cos(\el)*cos(\az)}, {cos(\el)*sin(\az)}, {sin(\el)});
}

\draw[gray!58, dashed, line width=0.35pt, opacity=0.70] (0,0,0) circle[radius=1];

\foreach \P in {ui,uj,uk,ul} {
    \draw[los] (O) -- (\P);
}

\fill[teal!55,   opacity=0.48] (ui) -- (uj) -- (uk) -- cycle;
\fill[orange!35, opacity=0.46] (ui) -- (uk) -- (ul) -- cycle;
\fill[teal!70,   opacity=0.44] (ui) -- (uj) -- (ul) -- cycle;
\fill[orange!70, opacity=0.44] (uj) -- (uk) -- (ul) -- cycle;

\draw[tetedge] (ui) -- (uj) -- (uk) -- (ui);
\draw[tetedge] (ui) -- (ul);
\draw[tetedgeDot] (ul) -- (uj);
\draw[tetedge] (uk) -- (ul);

\fill[black] (O) circle[radius=0.020];
\fill[black!45] (O) circle[radius=0.045];
\node[lab, anchor=north east] at (O) {Receiver};

\node[satpt] at (ui) {};
\node[satpt] at (uj) {};
\node[satpt] at (uk) {};
\node[satpt] at (ul) {};

\node[lab, anchor=south west] at (ui) {$\bm u_i$};
\node[lab, anchor=south east] at (uj) {$\bm u_j$};
\node[lab, anchor=west]       at (uk) {$\bm u_k$};
\node[lab, anchor=south]      at (ul) {$\bm u_\ell$};

\end{tikzpicture}
\caption{Unit-sphere representation of a four-satellite sub-configuration. The receiver is positioned at the origin, while the endpoints of the satellite LOS unit vectors, \(\bm u_i, \bm u_j, \bm u_k, \bm u_\ell\), define the vertices of the tetrahedron used to compute the geometric volume score.}
\label{fig:tetrahedron_unit_sphere}
\end{figure}

Since \(\mathbf H_S\in\mathbb R^{n\times 4}\), the Binet--Cauchy identity decomposes the Gram determinant into squared \(4\times4\) row minors:
\begin{equation}
\mathcal D(S)
=
\det(\mathbf H_S^T\mathbf H_S)
=
\sum_{\substack{Q\subset S\\ |Q|=4}}
\det(\mathbf H_Q)^2 ,
\label{eq:binet_cauchy}
\end{equation}
where \(\mathbf H_Q\) is the \(4\times4\) submatrix formed by the rows indexed by \(Q\). For \(Q=\{i,j,k,\ell\}\), row operations give
\begin{equation}
|\det(\mathbf H_Q)|
=
\left|
\det\!\begin{bmatrix}
\mathbf u_j-\mathbf u_i &
\mathbf u_k-\mathbf u_i &
\mathbf u_\ell-\mathbf u_i
\end{bmatrix}
\right|
=
6V_{ijk\ell}.
\label{eq:minor_volume}
\end{equation}
Here, \(V_{ijk\ell}\) is the volume of the tetrahedron formed by the four LOS endpoints \(\mathbf u_i,\mathbf u_j,\mathbf u_k,\mathbf u_\ell\) on the unit sphere, as illustrated in Fig.~\ref{fig:tetrahedron_unit_sphere}, following the classical four-satellite geometric interpretation~\cite{hsu1994relations}.
Therefore,
\begin{equation}
\mathcal D(S)
=
36W(S),
\qquad
W(S)
=
\sum_{\substack{\{i,j,k,\ell\}\subset S}}
V_{ijk\ell}^{2}.
\label{eq:wscore}
\end{equation}
Thus, \(W(S)\) is an accumulated volumetric score exactly proportional to the determinant term of the GDOP denominator. Combining \eqref{eq:gdop_ratio_kd} and \eqref{eq:wscore} gives
\begin{equation}
\GDOP(S)
=
\sqrt{
\frac{K(S)}{36W(S)}
}.
\label{eq:gdop_wscore}
\end{equation}
The proposed selector exploits this algebraic separation by using \(W(S)\) as a deterministic, matrix-inversion-free geometry proxy for low-complexity candidate ranking.

\section{Volumetric Selection and Cached Geometry}
\label{sec:vg_rc}

This section uses the accumulated volumetric score \(W(S)\) to construct a matrix-free greedy selector and then extends the selector to a cached-geometry implementation for repeated navigation updates.

\subsection{Hypergraph Formulation and Volume-Greedy Selection}
\label{subsec:vg}

The accumulated score \(W(S)\) in \eqref{eq:wscore} can be viewed as a weighted 4-uniform hypergraph: satellites are vertices, and each four-satellite subset \(\{i,j,k,\ell\}\subseteq\mathcal A\) is a hyperedge with weight
\begin{equation}
w_{ijk\ell}=V_{ijk\ell}^{2},
\qquad
W(S)=\sum_{\substack{\{i,j,k,\ell\}\subset S}}w_{ijk\ell}.
\label{eq:wscore_weight_sum}
\end{equation}
Thus, maximizing \(W(S)\) over \(n\) selected satellites is a weighted densest \(n\)-vertex subhypergraph problem~\cite{chlamtac2016densest}. We adopt a deterministic greedy selector, referred to as Volume-Greedy (VG), based on scalar marginal updates.
VG starts from the maximum-volume four-satellite seed and then adds satellites one at a time. At step \(m\), the current selected subset is \(S^{(m)}\), with \(|S^{(m)}|=m\). Adding \(p\in\mathcal A\setminus S^{(m)}\) creates only new quadruples involving \(p\), so the marginal gain is
\begin{equation}
\begin{aligned}
\Delta_W(p\mid S^{(m)})
&=
W(S^{(m)}\cup\{p\})-W(S^{(m)}) \\
&=
\sum_{\substack{\{i,j,k\}\subset S^{(m)}}}
w_{ijkp}.
\label{eq:wg_marginal_gain}
\end{aligned}
\end{equation}
This iterative, seed-and-expand framework defines VG: initialize \(S^{(4)}\) with the highest-volume hyperedge, then repeatedly append the satellite maximizing the marginal gain in \eqref{eq:wg_marginal_gain} until \(|S|=n\), as summarized in Algorithm~\ref{alg:vg_selector}.

\begin{algorithm}[h!]
\caption{Volume-Greedy (VG) satellite selection}
\label{alg:vg_selector}
\begin{algorithmic}[1]
\setlength{\itemsep}{1.5pt}
\Statex \textbf{Input:} Usable set \(\mathcal A\), subset size \(n\), weights \(\{w_{ijk\ell}\}\)
\Statex \textbf{Output:} Selected subset \(S_{\mathrm{VG}}\)

\State \(S^{(4)} \gets \displaystyle\arg\max_{\{i,j,k,\ell\}\subset\mathcal A} w_{ijk\ell}\)

\For{\(m=4,\ldots,n-1\)}
    \State \(p^\star \gets \displaystyle\arg\max_{p\in\mathcal A\setminus S^{(m)}} \Delta_W(p\mid S^{(m)})\)
    \State \(S^{(m+1)} \gets S^{(m)}\cup\{p^\star\}\)
\EndFor

\State \(S_{\mathrm{VG}}\gets S^{(n)}\)
\end{algorithmic}
\end{algorithm}

\subsection{Cached Geometry Reuse}
\label{subsec:rolling_cache}

\begin{figure*}[t]
\centering
\resizebox{0.96\textwidth}{!}{%
\begin{tikzpicture}[
    >=Stealth,
    block/.style={
        draw,
        rounded corners=3pt,
        minimum width=1.6cm,
        minimum height=0.8cm,
        align=center,
        font=\sffamily\small,
        line width=1.0pt,
        inner xsep=2pt,
        inner ysep=2pt
    },
    usable/.style={block, draw=themeBlue, fill=themeBlue!8, text=themeBlue!40!black},
    select/.style={block, draw=themeOrange, fill=themeOrange!8, text=themeOrange!40!black},
    eval/.style={block, draw=themeGray, fill=themeGray!8, text=themeGray!40!black},
    cache/.style={block, draw=themeTeal, fill=themeTeal!8, text=themeTeal!40!black},
    timeline/.style={draw=gray!50, line width=1.0pt},
    arrowLine/.style={line width=0.9pt}
]


\draw[timeline] (0,2.0) -- (19.2,2.0)
node[midway, above=1pt, font=\sffamily\small, text=themeTeal!80!black]
    {one cache period: \(0 \le t_e < \Trefresh\)};

\draw[themeTeal, line width=1.5pt] (0,1.8) -- (0,2.2);
\node[below=4pt, anchor=north west,
      font=\sffamily\bfseries\small, text=themeTeal!80!black] at (-0.5,1.8)
      {\(t=0\)};

\draw[themeTeal, line width=1.5pt] (19.2,1.8) -- (19.2,2.2);
\node[below=4pt, anchor=north east,
      font=\sffamily\bfseries\small, text=themeTeal!80!black] at (19.9,1.8)
      {\(\Trefresh\)};

\node[cache, minimum width=3.2cm] (cacheBox) at (0,3.5) {
    \textbf{Geometry cache setup}\\
    {\footnotesize compute \(w_{ijk\ell}^{(0)}\)}
};

\draw[->, themeTeal, arrowLine] (cacheBox.south) -- (0,2.2);

\path[fill=themeTeal!12, draw=themeTeal!50, dashed, line width=0.8pt, rounded corners=2pt]
    (0,0.6) rectangle (19.2,1.2);

\node[text=themeTeal!80!black, font=\sffamily\small\bfseries] at (9.5,0.9) {
    Cached volumetric weights reused over this interval
};


\draw[black!50] (0,-2.5) -- (19.2,-2.5);

\coordinate (epoch_k) at (3.2,-2.5);
\draw[black!60, line width=1.2pt] (3.2,-2.4) -- (3.2,-2.6)
    node[below=2pt, font=\sffamily\small] {$t_e$};

\node[usable] (A_k) at (1.2,-0.6) {$\mathcal A_e$};
\node[select] (S_k) at (3.2,-0.6) {$S_e$};
\node[eval] (H_k) at (5.2,-0.6) {\(\mathrm{Nav.}\)};

\draw[->, themeBlue, arrowLine] (A_k) -- (S_k);
\draw[->, themeOrange, arrowLine] (S_k) -- (H_k);

\node[text=themeBlue!80!black, font=\sffamily\scriptsize, align=center, anchor=north, yshift=-4pt] (lbl_A_k) at (A_k.south) {
    usable set\\updated
};
\node[text=themeOrange!80!black, font=\sffamily\scriptsize, align=center, anchor=north, yshift=-4pt] (lbl_S_k) at (S_k.south) {
    subset\\selected
};
\node[text=themeGray!80!black, font=\sffamily\scriptsize, align=center, anchor=north, yshift=-4pt] (lbl_H_k) at (H_k.south) {
    navigation solution\\using $S_e$
};

\begin{scope}[on background layer]
    \node[draw=gray!25, fill=gray!2, dashed, rounded corners=4pt, fit=(A_k) (H_k) (lbl_A_k) (lbl_S_k) (lbl_H_k), inner sep=5pt] (group_k) {};
\end{scope}
\draw[dashed, black!50, line width=0.8pt] (group_k.south -| epoch_k) -- (epoch_k);

\coordinate (epoch_kp1) at (9.5,-2.5);
\draw[black!60, line width=1.2pt] (9.5,-2.4) -- (9.5,-2.6)
    node[below=2pt, font=\sffamily\small] {$t_{e+1}$};

\node[usable] (A_kp1) at (7.5,-0.6) {$\mathcal A_{e+1}$};
\node[select] (S_kp1) at (9.5,-0.6) {$S_{e+1}$};
\node[eval] (H_kp1) at (11.5,-0.6)  {\(\mathrm{Nav.}\)};

\draw[->, themeBlue, arrowLine] (A_kp1) -- (S_kp1);
\draw[->, themeOrange, arrowLine] (S_kp1) -- (H_kp1);

\node[text=themeBlue!80!black, font=\sffamily\scriptsize, align=center, anchor=north, yshift=-4pt] (lbl_A_kp1) at (A_kp1.south) {
    usable set\\updated
};
\node[text=themeOrange!80!black, font=\sffamily\scriptsize, align=center, anchor=north, yshift=-4pt] (lbl_S_kp1) at (S_kp1.south) {
    subset\\selected
};
\node[text=themeGray!80!black, font=\sffamily\scriptsize, align=center, anchor=north, yshift=-4pt] (lbl_H_kp1) at (H_kp1.south) {
    navigation solution\\using $S_{e+1}$
};

\begin{scope}[on background layer]
    \node[draw=gray!25, fill=gray!2, dashed, rounded corners=4pt, fit=(A_kp1) (H_kp1) (lbl_A_kp1) (lbl_S_kp1) (lbl_H_kp1), inner sep=5pt] (group_kp1) {};
\end{scope}
\draw[dashed, black!50, line width=0.8pt] (group_kp1.south -| epoch_kp1) -- (epoch_kp1);

\node[font=\sffamily\bfseries\Large, text=gray!50, inner sep=0pt] at (12.65,-2.8) {$\cdots$};

\coordinate (epoch_kpr) at (16,-2.5);
\draw[black!60, line width=1.2pt] (16,-2.4) -- (16,-2.6)
    node[below=2pt, font=\sffamily\small] {$t_{e+r}$};

\node[usable] (A_kpr) at (14,-0.6) {$\mathcal A_{e+r}$};
\node[select] (S_kpr) at (16,-0.6) {$S_{e+r}$};
\node[eval] (H_kpr) at (18,-0.6)  {\(\mathrm{Nav.}\)};

\draw[->, themeBlue, arrowLine] (A_kpr) -- (S_kpr);
\draw[->, themeOrange, arrowLine] (S_kpr) -- (H_kpr);

\node[text=themeBlue!80!black, font=\sffamily\scriptsize, align=center, anchor=north, yshift=-4pt] (lbl_A_kpr) at (A_kpr.south) {
    usable set\\updated
};
\node[text=themeOrange!80!black, font=\sffamily\scriptsize, align=center, anchor=north, yshift=-4pt] (lbl_S_kpr) at (S_kpr.south) {
    subset\\selected
};
\node[text=themeGray!80!black, font=\sffamily\scriptsize, align=center, anchor=north, yshift=-4pt] (lbl_H_kpr) at (H_kpr.south) {
    navigation solution\\using $S_{e+r}$
};

\begin{scope}[on background layer]
    \node[draw=gray!25, fill=gray!2, dashed, rounded corners=4pt, fit=(A_kpr) (H_kpr) (lbl_A_kpr) (lbl_S_kpr) (lbl_H_kpr), inner sep=5pt] (group_kpr) {};
\end{scope}
\draw[dashed, black!50, line width=0.8pt] (group_kpr.south -| epoch_kpr) -- (epoch_kpr);

\draw[->, gray!50, line width=0.8pt] (H_k) -- (A_kp1);

\path
  (H_kp1.east) coordinate (a)
  ($(H_kp1.east)!0.18!(A_kpr.west)$) coordinate (b)
  ($(H_kp1.east)!0.78!(A_kpr.west)$) coordinate (c)
  (A_kpr.west) coordinate (d);
\draw[gray!50, line width=0.8pt] (a) -- (b);
\draw[gray!50, line width=0.8pt, dotted] (b) -- (c);
\draw[->, gray!50, line width=0.8pt] (c) -- (d);


\draw[->, themeTeal, line width=1.0pt] (3.2,0.6) -- (S_k.north);
\draw[->, themeTeal, line width=1.0pt] (9.5,0.6) -- (S_kp1.north);
\draw[->, themeTeal, line width=1.0pt] (16,0.6) -- (S_kpr.north);

\end{tikzpicture}%
}
\caption{Cached-geometry mechanism. Four-satellite volumetric weights are constructed once per cache period and reused across navigation epochs.}
\label{fig:rolling-cache-pipeline}
\end{figure*}
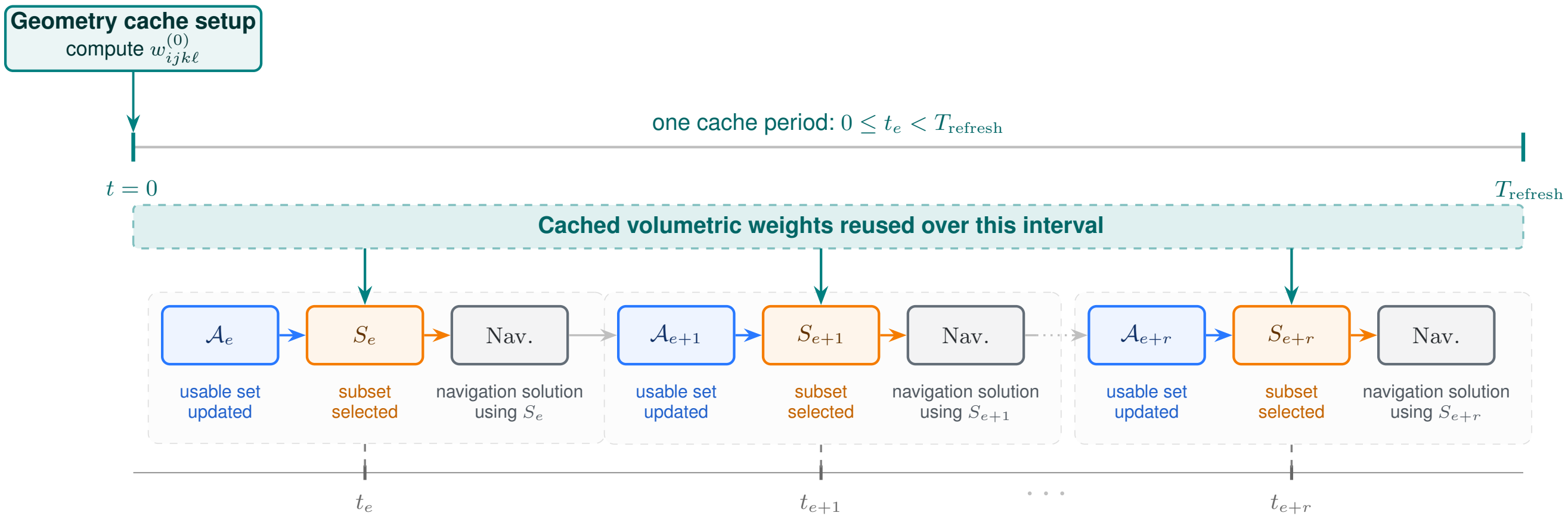

The preceding formulation describes a single snapshot. In continuous receiver operation, however, applying VG at every epoch requires rebuilding the four-satellite volumetric-weight table \(\{w_{ijk\ell}\}\) and performing greedy expansion. The corresponding uncached per-epoch selection time is
\begin{equation}
T_{\mathrm{UC}}
=
T_{\mathrm{setup}}
+
T_{\mathrm{greedy}}.
\label{eq:uncached-runtime}
\end{equation}
Here, \(T_{\mathrm{setup}}\) denotes the cost of constructing the four-satellite volumetric-weight table, while \(T_{\mathrm{greedy}}\) denotes the cost of greedy subset expansion using the available weights. 

For large GNSS/LEO candidate pools, \(T_{\mathrm{setup}}\) can dominate the overall selection time.
The cached VG implementation eliminates this redundant per-epoch overhead by reusing the volumetric weights across multiple navigation epochs over a cache period of duration $\Trefresh$, while maintaining dynamic subset selection at each epoch. At the beginning of a cache period, indexed by \(t=0\), let \(\mathcal A_0\) denote the usable satellite set. Cached VG then computes and stores
\begin{equation}
    w_{ijk\ell}^{(0)}
    =
    V_{ijk\ell}^{2}(0),
    \qquad
    \{i,j,k,\ell\}\subseteq\mathcal A_0 .
\end{equation}
At each epoch \(t_e\in[0,\Trefresh)\), the receiver reruns VG using the cached volumetric weights \(w_{ijk\ell}^{(0)}\) over the cached usable pool \(\mathcal A(t_e)\cap\mathcal A_0\). Fig.~\ref{fig:rolling-cache-pipeline} illustrates this two-time-scale operation: the volumetric table is refreshed once per cache period, whereas the selected subset is updated at every navigation epoch, with epoch rate \(f_e\).

The cached-geometry architecture amortizes the setup cost over the cache period. Since one cache period supports \(f_e\Trefresh\) navigation epochs, the effective per-epoch cost is
\begin{equation}
\bar T_{\mathrm{C}}
=
\underbrace{T_{\mathrm{lookup}}+T_{\mathrm{greedy}}\vphantom{\frac{T_{\mathrm{setup}}}{f_e\Trefresh}}}_{\text{online operations}}
+
\underbrace{
\frac{T_{\mathrm{setup}}}
{f_e\Trefresh}
}_{\text{amortized setup overhead}}.
\label{eq:amortized-runtime}
\end{equation}
Therefore, cached VG spreads the volumetric-table construction across \(f_e\Trefresh\) epochs while keeping only lookup and volume accumulation online. For example, with \(f_e=10\,\mathrm{Hz}\) and \(\Trefresh=100\,\mathrm{s}\), one cache period supports \(10^3\) epochs. Thus, the satellite volumetric table is constructed once per \(100\,\mathrm{s}\) rather than once per \(0.1\,\mathrm{s}\). The measured runtimes in Sec.~\ref{sec:results} provide implementation-level evidence for this amortized workload reduction.

\section{Experimental Protocol}

The experiments evaluate two aspects of the proposed framework. First, we compare the volumetric selector against representative GDOP-based baselines to quantify the accuracy--runtime tradeoff induced by using the accumulated tetrahedral-volume score for candidate ranking. Second, we evaluate the cached-geometry implementation to quantify the runtime--staleness tradeoff introduced by reusing cached four-satellite volumetric weights across multiple navigation epochs. 
The evaluated methods include a GDOP reference (representing the exact brute-force optimum when exhaustive search is feasible and the best-found alternative otherwise), Sherman--Morrison GDOP Greedy (SM-GDOP)~\cite{shi2023fast}, the super-fast power-series-expansion variant (SF-PSE, labeled PSE in the figures)~\cite{liu2024superfast}, and the proposed uncached and cached VG selectors. SM-GDOP and SF-PSE provide complementary efficient baselines using exact rank-one GDOP updates and approximate inverse-based scores, respectively; neither requires repeated full matrix inversion. Both baselines and VG use the same maximum-volume four-satellite seed. Timing includes the full tetrahedral-table construction used for this shared initialization.

\begin{figure}[t!]
    \centering
    \includegraphics[width=\columnwidth]{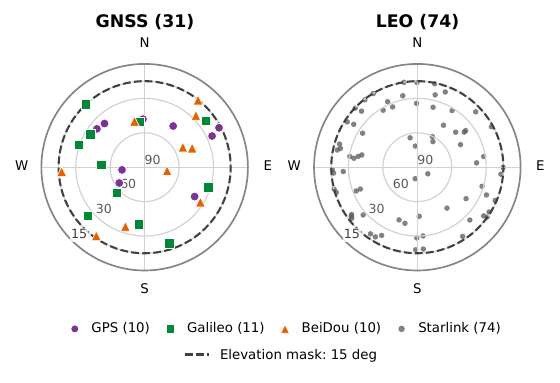}
    \caption{Representative KAUST/Thuwal skyplots for the GNSS and hypothetical range-capable LEO geometries under a common \(15^\circ\) elevation mask. The panels contrast the GPS/Galileo/BeiDou visible set with the denser LEO candidate layer.}
    \label{fig:gec-leo-skyplot}
\end{figure}

The simulation environment assumes a receiver at the KAUST/Thuwal campus in Saudi Arabia \((22.31^\circ\mathrm{N},\,39.10^\circ\mathrm{E})\), with a \(15^\circ\) elevation mask. The GNSS configuration comprises GPS, Galileo, and BeiDou, propagated from multi-GNSS broadcast ephemerides. The LEO layer is used as a geometry-layer stress test: historical Starlink two-line element (TLE) data from Space-Track~\cite{spacetrack} are propagated with SGP4~\cite{vallado2006revisiting}, and every LEO satellite above the elevation mask is treated as a hypothetical range-capable candidate.\footnote{The LEO scenarios are hypothetical geometry-layer cases and are not intended to represent operational Starlink availability. In this paper, LEO visibility refers only to geometric LOS visibility above the elevation mask.}

Fig.~\ref{fig:gec-leo-skyplot} illustrates the candidate geometries for two separately evaluated scenarios: GNSS-only selection of \(n=10\) measurements from GPS, Galileo, and BeiDou, and LEO-only selection of \(n=12\) hypothetical range measurements from Starlink satellites. Over the experimental window, the mean geometrically visible candidate counts are \(27.7\) and \(90.3\) for GNSS and LEO, respectively. These scenarios assess the runtime--GDOP tradeoff across contrasting candidate-pool sizes, geometric diversity, and orbital dynamics.

\begin{figure*}[htbp]
\centering
\begin{subfigure}[b]{0.49\textwidth}
    \centering
    \includegraphics[width=\textwidth]{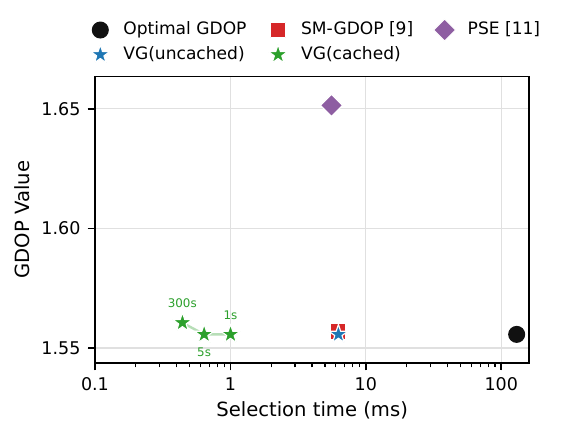}
    \caption{GNSS geometry}
    \label{fig:pareto-gnss}
\end{subfigure}
\hfill
\begin{subfigure}[b]{0.49\textwidth}
    \centering
    \includegraphics[width=\textwidth]{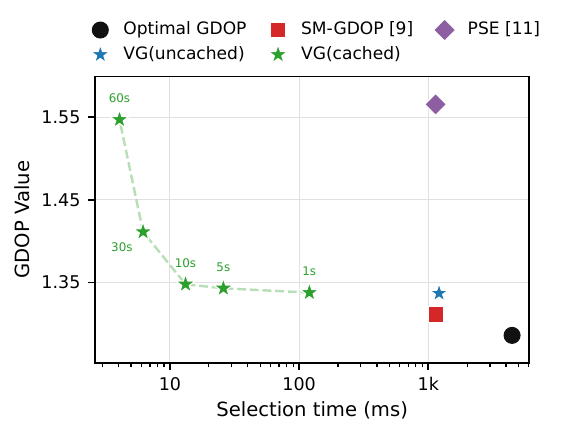}
    \caption{LEO geometry}
    \label{fig:pareto-leo}
\end{subfigure}
\caption{Selection time--GDOP tradeoff profiles for (a) GNSS and (b) LEO geometries. Markers report mean GDOP versus median per-epoch selection time. For cached VG, each marker corresponds to a different cache-refresh interval \(T_{\mathrm{refresh}}\).}
\label{fig:pareto-profiles}
\end{figure*}

For the uncached VG, the per-epoch selection time follows~\eqref{eq:uncached-runtime} and includes both volumetric-table construction and sequential greedy expansion. For the cached variant, operational efficiency is evaluated using the amortized per-epoch cost \(\bar T_{\mathrm{C}}\) defined in \eqref{eq:amortized-runtime}, assuming a navigation update rate of \(f_e=10\,\mathrm{Hz}\). The cache-refresh study contrasts GNSS and dense LEO layers to evaluate the framework under slowly varying and rapidly changing geometric topologies, respectively. Each point on the runtime--GDOP frontier reports the mean GDOP against the median per-epoch selection time over the evaluation interval.

\section{Results}
\label{sec:results}

We evaluate the operational efficiency of the proposed volumetric selection variants against representative state-of-the-art baselines within a unified runtime--accuracy framework. Algorithmically, VG replaces repetitive, matrix-intensive candidate scoring with scalar marginal accumulation over four-satellite volumetric weights, with the cached configuration further amortizing the dominant table-construction overhead across multiple navigation epochs. Consequently, these computational advantages scale favorably in dense candidate pools, where iterative geometry-table reconstruction otherwise constitutes the primary real-time bottleneck.
Fig.~\ref{fig:pareto-profiles} summarizes the resulting runtime--accuracy behavior for the GNSS and LEO geometries in Figs.~\ref{fig:pareto-gnss} and~\ref{fig:pareto-leo}, respectively, where each marker reports the mean selected GDOP against the median per-epoch execution time over the evaluation interval.
This representation exposes the GDOP penalty introduced by replacing exact GDOP ranking with the volumetric proxy, the additional cache-staleness penalty induced by reusing geometry weights across epochs, and the runtime reduction obtained through cached geometry reuse.

Under GNSS configurations, the uncached volumetric selector closely tracks the optimal reference with runtime comparable to the evaluated baselines. Once cached geometry reuse is introduced, the online execution time is reduced to a low-latency regime. This behavior is enabled by the slow angular dynamics of GNSS orbits, which allow the cached tetrahedral weights to remain reliable over extended intervals. As \(T_{\mathrm{refresh}}\) increases, the method achieves runtime relief with negligible geometric degradation. The practical impact of the observed GDOP gaps is also limited: under the standard equal-variance ranging model, a relative GDOP increase of \(\epsilon\) corresponds approximately to an \(\epsilon\)-level increase in the geometry-driven solution RMS error. Thus, the cache-induced runtime reduction is obtained with only marginal expected positioning impact.

The dense LEO configuration exhibits a sharper cache-refresh tradeoff. While the expanded LEO geometry yields lower absolute GDOP values due to enhanced spatial diversity, the large candidate pool combinatorially increases the per-epoch table setup cost for uncached methods. The cached implementation mitigates this bottleneck by distributing the weight table construction cost over multiple navigation epochs. However, the rapid orbital motion of LEO spacecraft accelerates geometric decorrelation, making the selection fidelity more sensitive to cache latency and requiring a moderate refresh period to prevent visible GDOP degradation. Overall, these profiles validate the accumulated tetrahedral-volume score as an effective surrogate for exact GDOP minimization. The resulting memory footprint, which scales with \(\binom{N}{4}\), should therefore be considered when choosing the cached candidate-pool size.

\section{Conclusion}

In this paper, we introduced a geometry-driven satellite selection framework for redundant GNSS and pseudorange-like LEO PNT snapshots. By expressing the determinant term of the common-clock four-state GDOP model as an accumulated squared volume over LOS-endpoint tetrahedra, the proposed formulation converts subset selection into a volumetric scoring problem. The resulting Volume-Greedy (VG) selector ranks candidates through marginal tetrahedral-volume gain, avoiding matrix inversion during greedy expansion while closely tracking GDOP-based references in the tested geometries.

To reduce the repeated \(O\!\left(\binom{N}{4}\right)\) geometry-table construction cost, we introduced a cached implementation of VG. This cached mode amortizes the four-satellite geometry table over multiple navigation epochs while still updating the effective usable satellite pool and recomputing the selected subset at every epoch. The results show that cache refresh must be constellation-aware: slowly varying GNSS geometries tolerate longer reuse, whereas LEO-rich geometries require shorter refresh intervals to limit stale-geometry degradation. Since the cached geometry table scales combinatorially with candidate-pool size, memory footprint should also be considered when deploying the method over dense candidate sets.

Future work will extend the deterministic volumetric cache toward measurement-weighted and constellation-dynamics-aware selection. In this direction, fixed cache intervals can be replaced by adaptive refresh policies triggered by receiver motion, LOS angular drift, candidate-set changes, or measurement-weight variations, while the underlying model can be expanded to include additional timing/Doppler states and integrity-aware exclusion constraints.

\section*{Acknowledgment}

This publication is based upon work supported by King Abdullah University
of Science and Technology (KAUST) under Award No.~ORFS-CRG12-2024-6478.

\bibliographystyle{IEEEtran}
\bibliography{ref}
\end{document}